\documentclass[preprint2]{aastex701}
\usepackage{amsmath,bm}
\usepackage{tikz}
\usepackage{tikz-3dplot}
\usetikzlibrary{arrows.meta, decorations.markings}

\begin{document}

\title{On the Interpretation of Gaussian Separation for Solar Magnetic Fields}

\author[orcid=0000-0001-5100-2354]{Michael S. Wheatland} 
\affiliation{Sydney Institute for Astronomy, School of Physics, The University of Sydney, NSW 2006, Australia}
\email[show]{michael.wheatland@sydney.edu.au}

\correspondingauthor{Michael S. Wheatland}

\author[orcid=0000-0001-8042-2358]{Abhinav G. Iyer}
\affiliation{Sydney Institute for Astronomy, School of Physics, The University of Sydney, NSW 2006, Australia}
\email{aiye0287@uni.sydney.edu.au}  

\begin{abstract}

The Gaussian separation method \citep{gauss1877,backus1986,schuck_origin_2022,2026ApJ..1008..177W} represents the solar photospheric magnetic field $\bm{B}$ (neglecting a constant component) as $\bm{B} = \bm{B}^{>}+\bm{B}^<+\bm{B}^T$, where $\bm{B}^{>}$ is attributed to currents above the photosphere, $\bm{B}^{<}$ is due to currents below, and $\bm{B}^T$ is a toroidal component attributed to currents crossing the photosphere. However, we show that interpreting $\bm{B}^{>}$ and $\bm{B}^{<}$ independently of $\bm{B}^T$ involves unphysical currents above and below the photosphere, respectively. The correct physical interpretation is that currents above the photosphere produce the photospheric field $\bm{B}^{>}+\frac{1}{2}\bm{B}^T$, and currents below produce the photospheric field $\bm{B}^{<}+\frac{1}{2}\bm{B}^T$. Because photospheric currents may extend up into the corona where they may energize solar activity, this distinction is critical for the correct application of Gaussian separation in the solar context.

\end{abstract}

%\keywords{} --- \uat{} --- \uat{}{739} --- %\uat{Interstellar medium}{847} --- %\uat{Stellar astronomy}{1583} --- %\uat{Solar physics}{1476}}


\section{Introduction} 
Coronal magnetic fields are the drivers for solar activity, including solar flares and coronal mass ejections. These events involve the sudden, explosive release of energy associated with electric currents flowing in the corona. Coronal magnetic fields (and their associated currents) are difficult to measure directly, and instead they are reconstructed, based on measurements of the vector magnetic field at the photosphere and assuming a coronal field model (e.g.,  \citet{wiegelmann_review}).

Recently, \citet{schuck_origin_2022} demonstrated that it is possible to derive additional information from the photospheric magnetic field on the currents above and below the photosphere, using Gaussian separation~\citep{gauss1877,backus1986}. Specifically, the photospheric field $\bm{B}$ can be decomposed as
\begin{equation}
        \bm{B} =  \bm B^> + \bm B^< + \bm B^T + \bm B^M,
        \label{eq:Gauss-Backus}
    \end{equation}
where $\bm B^>$ is due to currents above the photosphere (in the ``solar atmosphere''), $\bm B^<$ is due to currents below the photosphere, $\bm B^T$ is a field tangential to the photosphere due to currents crossing the surface, and $\bm B^M$ is a mean field (which can be assumed to be zero if the photospheric region is sufficiently wide such that it contains all relevant magnetic flux). The components $\bm B^>$, $\bm B^<$ and $\bm B^T$ can be calculated uniquely given the photospheric vector magnetic field.

%% Ring current figure -- Fig 1

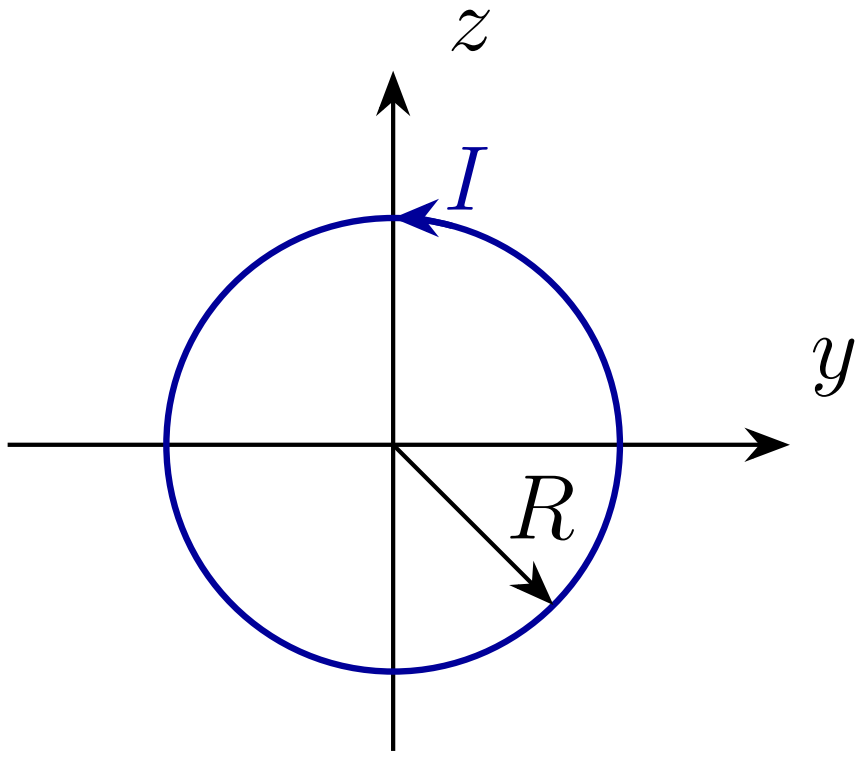
\begin{figure}[ht!]
\centering
\begin{tikzpicture}[
    >=Stealth,
    axis/.style={black, thick, -{Stealth[length=3mm]}},
    current/.style={blue!60!black, very thick},
    currentarrow/.style={
        blue!60!black, very thick,
        -{Stealth[length=3mm,width=2.5mm]}
    },scale=0.75
]

% Radius
\def\R{2}

% Coordinate axes
\draw[axis] (-3.4,0) -- (3.5,0);
\draw[axis] (0,-2.7) -- (0,3.3);

% Axis labels
\node[above right] at (3.5,0.25) {\Large $y$};
\node[above right] at (0.3,3.3) {\Large $z$};

% Circular current loop
\draw[current] (0,0) circle (\R);

% Current direction arrow at top of circle
% Counterclockwise current
\draw[currentarrow]
    (75:\R) arc[start angle=75,end angle=90,radius=\R];

% Current label
\node[blue!60!black] at (0.65,2.35) {\Large $I$};

% Radius vector at -45 degrees
\draw[black, thick, -{Stealth[length=3mm]}]
    (0,0) -- (-45:\R);

% Radius label
\node at (1.3,-0.55) {\Large $R$};

\end{tikzpicture}
\caption{A ring current with current $I$ and radius $R$ in the $y$-$z$ plane centered on the origin.  }
    \label{fig:ring_current}
\end{figure}

%%%%%%%%%%%%%%%%%%%%%%%%%%%%%%%%%%
Carl Gauss \citep{gauss1877} introduced his method in the context of the Earth's surface magnetic field (see \citet{gauss_separation} for a translation), and it has subsequently been applied to other planetary bodies, but \citet{schuck_origin_2022} introduced it for the first time in the solar context. They used a formulation in spherical coordinates and identified the approach with a poloidal-toroidal decomposition, where $\bm B^>$ and $\bm B^<$ are the poloidal components and $\bm B^T$ is the toroidal component. A spherical harmonic solution was presented for the toroidal and poloidal components (labelled ``Carl's Indirect Coronal Current Imager'' or CICCI), and the method was applied to solar active region data leading to the inference of electric currents in the solar atmosphere and sub-photosphere, running nearly parallel to the main active region polarity inversion line or PIL (the line on the photosphere where the vertical component of the field is zero, separating strong magnetic flux regions of opposite polarity). \citet{2026ApJ..1008..177W} presented Gaussian separation in Cartesian coordinates and derived the field components using Fourier transforms, and confirmed the identification of large parallel currents above and below PILs in two active regions. 

Gaussian separation has begun to find application for solar magnetic fields. \citet{schuck2024disentangling} used the Biot-Savart law to separate the field above the photosphere into components $\bm{B}_{\rm BS}(\bm{J})$ and $\bm{B}_{\rm BS}(\bm{J}^*)$ due to currents above ($\bm{J}$) and below ($\bm{J}^*$) the photosphere, and to further separate the potential and closed (non-potential) components of each field. They showed that Gaussian separation can be used to calculate the potential contributions to the magnetic energy due to $\bm{J}$ and $\bm{J}^*$ from photospheric magnetic field values. \citet{titov2025} introduced the magnetogram-matching Biot-Savart law (MBSL), which allows an alternative decomposition of the photospheric field $\bm{B}=\bm{B}_0+\bm{B}^T+\bm{B}_{\tilde{S}}$, where $\bm{B}_0$ corresponds to the potential field with a normal component in the boundary matching the observed normal component, $\bm{B}^T$ is the same toroidal component as in Equation~(\ref{eq:Gauss-Backus}), and $\bm{B}_{\tilde{S}}$ is a field tangent to the photosphere produced by coronal currents, sub-photospheric closure currents, and auxiliary fictitious sources. The components $\bm{B}_0$ and $\bm{B}_{\tilde{S}}$ are linearly related to the Gaussian separation components $\bm B^>$ and $\bm B^<$. \citet{2026ApJ..1004..112I} demonstrated the use of Gaussian separation to validate nonlinear force-free coronal magnetic field models, and confirmed the presence in the models of large currents above active region PILs.

Gauss' original formulation of Gaussian separation assumed that currents do not cross the surface, which is appropriate in the geomagnetic context. This was generalised to the decomposition in Equation~(\ref{eq:Gauss-Backus}) by \citet{backus1986}. In solar active regions, the currents crossing the photosphere continue into the coronal currents which energise flares and CMEs. Hence the currents crossing the photosphere are critical to any interpretation of the decomposition.

%% Ring current decomposition figure -- Fig 2

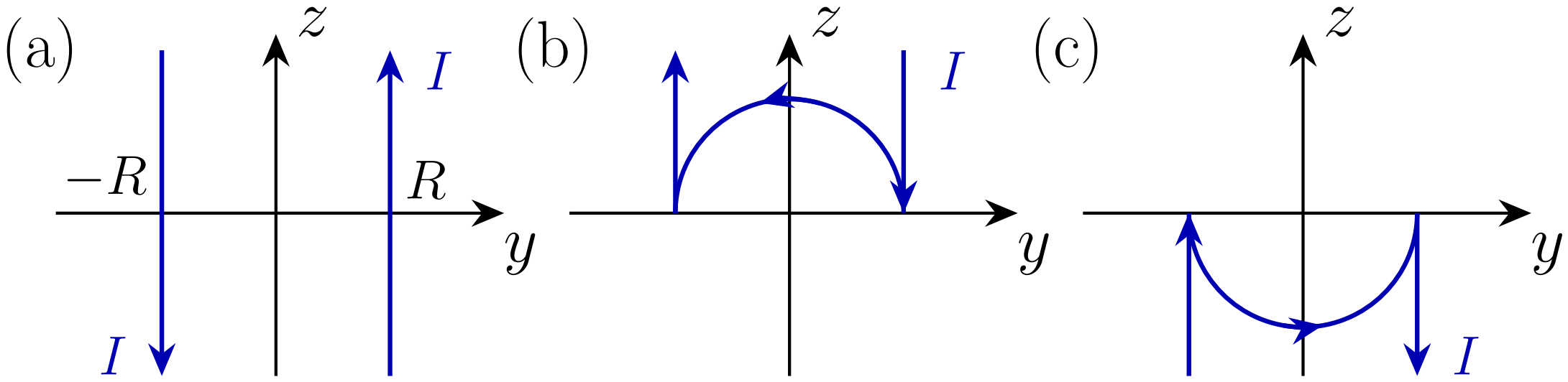
\begin{figure*}[ht!]
\centering
\begin{tikzpicture}[
    >=Stealth,
    axis/.style={
        black, thick,
        -{Stealth[length=3mm,width=2.5mm]}
    },
    wire/.style={
        blue!70!black, very thick
    },
    arrow/.style={
        blue!70!black, very thick,
        -{Stealth[length=3mm,width=2.5mm]}
    },
    every node/.style={font=\large},scale=0.75
]

% Parameters
\def\R{1.4}
\def\H{2.0}
\def\sep{6.3}

% ==================================================
% Panel (a): Two parallel straight wires
% ==================================================
\begin{scope}[shift={(0,0)}]

% Panel label
\node at (-2.9,2.0) {\Large (a)};

% Coordinate axes
\draw[axis] (-2.7,0) -- (2.8,0);
\draw[axis] (0,-2.0) -- (0,2.2);

% Axis labels
\node at (3.0,-0.5) {\Large $y$};
\node at (0.45,2.35) {\Large $z$};

% Left wire: downward current
\draw[arrow] (-\R,\H) -- (-\R,-\H);

% Right wire: upward current
\draw[arrow] (\R,-\H) -- (\R,\H);

% Position labels
\node[above left] at (-\R,0) {$-R$};
\node[above right] at (\R,0) {$R$};

% Current labels
\node[blue!70!black] at (-2.0,-1.75) {$I$};
\node[blue!70!black] at (2.0,1.75) {$I$};

\end{scope}

% ==================================================
% Panel (b): Upper semicircular wire
% ==================================================
\begin{scope}[shift={(\sep,0)}]

% Panel label
\node at (-2.9,2.0) {\Large (b)};

% Coordinate axes
\draw[axis] (-2.7,0) -- (2.8,0);
\draw[axis] (0,-2.0) -- (0,2.2);

% Axis labels
\node at (3.0,-0.5) {\Large $y$};
\node at (0.45,2.35) {\Large $z$};

% Left vertical wire: upward current
\draw[arrow] (-\R,0) -- (-\R,\H);

% Right vertical wire: downward current
\draw[arrow] (\R,\H) -- (\R,0);

% Upper semicircle
\draw[wire]
    (-\R,0)
    arc[start angle=180,end angle=0,radius=\R];

% Current arrow on upper semicircle
% Direction: RIGHT to LEFT
\draw[arrow]
    (75:\R)
    arc[start angle=75,end angle=105,radius=\R];

% Current label
\node[blue!70!black] at (2.0,1.75) {$I$};

\end{scope}

% ==================================================
% Panel (c): Lower semicircular wire
% ==================================================
\begin{scope}[shift={(2*\sep,0)}]

% Panel label
\node at (-2.9,2.0) {\Large (c)};

% Coordinate axes
\draw[axis] (-2.7,0) -- (2.8,0);
\draw[axis] (0,-2.0) -- (0,2.2);

% Axis labels
\node at (3.0,-0.5) {\Large $y$};
\node at (0.45,2.35) {\Large $z$};

% Left vertical wire: upward current
\draw[arrow] (-\R,-\H) -- (-\R,0);

% Right vertical wire: downward current
\draw[arrow] (\R,0) -- (\R,-\H);

% Lower semicircle
\draw[wire]
    (-\R,0)
    arc[start angle=180,end angle=360,radius=\R];

% Current arrow on lower semicircle
% Direction: LEFT to RIGHT
\draw[arrow]
    (260:\R)
    arc[start angle=260,end angle=280,radius=\R];

% Current label
\node[blue!70!black] at (2.0,-1.75) {$I$};

\end{scope}

\end{tikzpicture}
\caption{The current systems associated with the Gaussian separation of the field in the $x$-$y$ plane for the ring current. Panel (a): the current system producing $\bm{B}^T$. Panels (b) and (c): the currents systems producing $\bm{B}^>$ and $\bm{B}^<$, respectively.}
  \label{fig:ring_current_decomposition}
\end{figure*}

%%%%%%%%%%%%%%%%%%%%%%%%%%%%%%%%%%

In this paper we show that interpreting the photospheric components $\bm B^>$, $\bm B^<$, and $\bm B^T$ in Equation~(\ref{eq:Gauss-Backus}) separately implies unphysical atmospheric and sub-photospheric currents. These result from the artificial separation of currents which cross the photosphere from their continuation into the atmosphere above, and the sub-photosphere below. In Section~\ref{sec:ring_current} we use the simple analytic example of a ring current (in Cartesian coordinates) to understand the problem, and to show how to identify the field components due to physical currents above and below the photosphere. In Section~\ref{sec:general_case} we show that the same logic applies to any current distribution at the photosphere (again in Cartesian coordinates). In Section~\ref{sec:application} we demonstrate the determination of the field components for physical currents above and below the photosphere for solar data. In Section~5 we draw conclusions.

\section{Ring current distribution} 
\label{sec:ring_current}
We consider the ring current shown in Figure~\ref{fig:ring_current}. The application of Gaussian separation to this current distribution was presented in~\citet{2026ApJ..1004..112I}, and the approach here initially follows that treatment but expands upon it.

The toroidal field component $\bm{B}^T$ in the $x$-$y$ plane is given by 
\begin{equation}
\bm{B}^T = \bm{\nabla} \times \left[T(x,y)\bm{\hat{z}}\right],
\label{eq:def_toroidal_potential}
\end{equation}
where $T(x,y)$ is the toroidal potential, which satisfies 
\begin{equation}
\nabla_{h}^2 T (x,y) =-\mu_0 J_z (x,y,0),
\label{eq:toroidal_potential_poisson}
\end{equation}
with $\nabla_{h}^2 = \frac{\partial^2}{\partial x^2}+\frac{\partial^2}{\partial y^2}$ (see~\citet{2026ApJ..1008..177W} for the derivation of Gaussian separation in Cartesian coordinates).

For the ring current shown in Figure~\ref{fig:ring_current}, the current density in the $x$-$y$ plane is
\begin{equation}
J_z(x,y,0)= I\left[\delta (\bm{r}-R\hat{\bm{y}})-\delta (\bm{r}+R\hat{\bm{y}})\right]
\label{eq:jz_ring}
\end{equation}
where $\bm{r}=x\hat{\bm{x}}+y\hat{\bm{y}}$. The solution to $\nabla_{h}^2 G(\bm{r};\bm{r}^{\prime}) = \delta (\bm{r}-\bm{r}^{\prime})$ is the Green's function $G(\bm{r};\bm{r}^{\prime}) = \frac{1}{2\pi}\ln |\bm{r}-\bm{r}^{\prime}|.$ Hence the toroidal potential for the ring current is 
\begin{equation}
\begin{split}
    T(x,y) = -\frac{\mu_0 I}{2\pi} \biggl( &\ln\sqrt{x^2+(y-R)^2} \\
    &- \ln\sqrt{x^2+(y+R)^2} \biggr).
\end{split}
\end{equation}
From Equation~(\ref{eq:def_toroidal_potential}), it then follows that the field components are 
\begin{equation}
B_x^T(x,y) = B_x^L(x,y-R)-B_x^L(x,y+R)
\label{eq:btor_x_ring}
\end{equation}
and
\begin{equation}
B_y^T(x,y) = B_y^L(x,y-R)-B_y^L(x,y+R),
\label{eq:btor_y_ring}
\end{equation}
where
\begin{equation}
B_x^L(x,y)=-\frac{\mu_0 I}{2\pi}\frac{y}{x^2+y^2}
\label{eq:Bx_line_current_origin}
\end{equation}
and 
\begin{equation}
B_y^L(x,y) = \frac{\mu_0 I}{2\pi}\frac{x}{x^2+y^2}.
\label{eq:By_line_current_origin}
\end{equation}
Equations~(\ref{eq:Bx_line_current_origin}) and~(\ref{eq:By_line_current_origin}) are the Cartesian components of $\bm{B}^L=\mu_0I\hat{\boldsymbol{\phi}}/(2\pi r)$, i.e., the field due to an infinite line current along the $z$-axis. It follows that the field $\bm{B}^T$ in the $x$-$y$ plane for the ring current is the field of two vertical line currents, as shown in panel (a) of Figure~\ref{fig:ring_current_decomposition}. This is consistent with the fact that the definition of $T(x,y)$ --- Equations~(\ref{eq:def_toroidal_potential}) and~(\ref{eq:toroidal_potential_poisson}) --- contains no information about the paths of the currents above and below the $x$-$y$ plane.

The total field in the $x$-$y$ plane is $\bm{B}=\bm{B}^T+\bm{B}^>+\bm{B}^<$, and $\bm{B}^>$ and $\bm{B}^<$ are due to currents above and below the plane respectively. It follows that the current system in $z>0$ producing $\bm{B}^>$ is that shown in panel (b) of Figure~\ref{fig:ring_current_decomposition}, and the current system in $z<0$ producing $\bm{B}^<$ is that shown in panel (c) of Figure~\ref{fig:ring_current_decomposition}. In each case there is a half ring of current, and two half-infinite line currents which are directed opposite to their counterparts in panel (a) of the figure. The cusps in the current paths ensure that 
\begin{equation}
\bm{\nabla}_{h} \times \bm{B}^> = \bm{\nabla}_{h} \times \bm{B}^< = 0
\end{equation}
where $\bm{\nabla}_{h}=\frac{\partial}{\partial x}\hat{\bm{x}}+\frac{\partial}{\partial y}\hat{\bm{y}}$, i.e., the fields $\bm{B}^>$ and $\bm{B}^<$ are potential in the plane, as required. The summation of the three current systems [(a), (b), and (c)] reproduces the ring current in Figure~\ref{fig:ring_current}.

Panels (a), (b), and (c) in Figure~\ref{fig:ring_current_decomposition} each contain unphysical currents: the infinite and half-infinite line currents. The physical currents above and below the plane (which include currents at $z=0$ in each case) are those shown in Figure~\ref{fig:ring_current_physical_currents}: two half rings of current. The decomposition of the field in the plane into components due to physical currents above, below, and crossing the plane is
\begin{equation}
\bm{B}=\bm B^>_{\rm phys}+\bm B^<_{\rm phys},
\label{eq:physical_decomposition}
\end{equation}
where
    \begin{equation}
        \bm B^>_{\rm phys} = \bm B^> + \frac{1}{2} \bm B^T,
        \label{eq:B>phys}
    \end{equation}
and 
    \begin{equation}
        \bm B^<_{\rm phys} = \bm B^< + \frac{1}{2} \bm B^T.
        \label{eq:B<phys}
    \end{equation}
This uses the symmetry of the contributions at $z=0$ due to the line currents above and below the plane. 

%% Biot Savart currents above and below -- Fig 3

\begin{figure}
\centering
\begin{tikzpicture}[
    axis/.style={
        black, thick,
        -{Stealth[length=3mm,width=2.5mm]}
    },
    wire/.style={
        blue!65!black, very thick
    },
    currentarrow/.style={
        blue!65!black, very thick,
        -{Stealth[length=3mm,width=2.5mm]}
    },scale=0.65
]

% Parameters
\def\R{1.4}
\def\sep{6.5}

% ==================================================
% Panel (a): Upper semicircle
% ==================================================
\begin{scope}[shift={(0,0)}]

% Panel label
\node[font=\Large] at (-2.6,1.9) {(a)};

% Coordinate axes
\draw[axis] (-2.6,0) -- (3.0,0);
\draw[axis] (0,-2.0) -- (0,2.2);

% Axis labels
\node[font=\Large] at (3.1,-0.5) {$y$};
\node[font=\Large] at (0.6,2.25) {$z$};

% Upper semicircle
\draw[wire]
    (\R,0)
    arc[start angle=0,end angle=180,radius=\R];

% Current arrow at top: LEFT
\draw[currentarrow]
    (70:\R)
    arc[start angle=70,end angle=90,radius=\R];

% Current label
\node[blue!65!black,font=\Large]
    at (1.65,1.2) {$I$};

\end{scope}

% ==================================================
% Panel (b): Lower semicircle
% ==================================================
\begin{scope}[shift={(\sep,0)}]

% Panel label
\node[font=\Large] at (-2.6,1.9) {(b)};

% Coordinate axes
\draw[axis] (-2.6,0) -- (3.0,0);
\draw[axis] (0,-2.0) -- (0,2.2);

% Axis labels
\node[font=\Large] at (3.1,-0.5) {$y$};
\node[font=\Large] at (0.6,2.25) {$z$};

% Lower semicircle
\draw[wire]
    (-\R,0)
    arc[start angle=180,end angle=360,radius=\R];

% Current arrow at bottom: RIGHT
\draw[currentarrow]
    (250:\R)
    arc[start angle=250,end angle=270,radius=\R];

% Current label
\node[blue!65!black,font=\Large]
    at (1.65,-1.2) {$I$};

\end{scope}

\end{tikzpicture}
\caption{The physical current systems above and below the $x$-$y$ plane for the ring current. A half ring of current above (a), and a half ring of current below (b).}
  \label{fig:ring_current_physical_currents}
\end{figure}
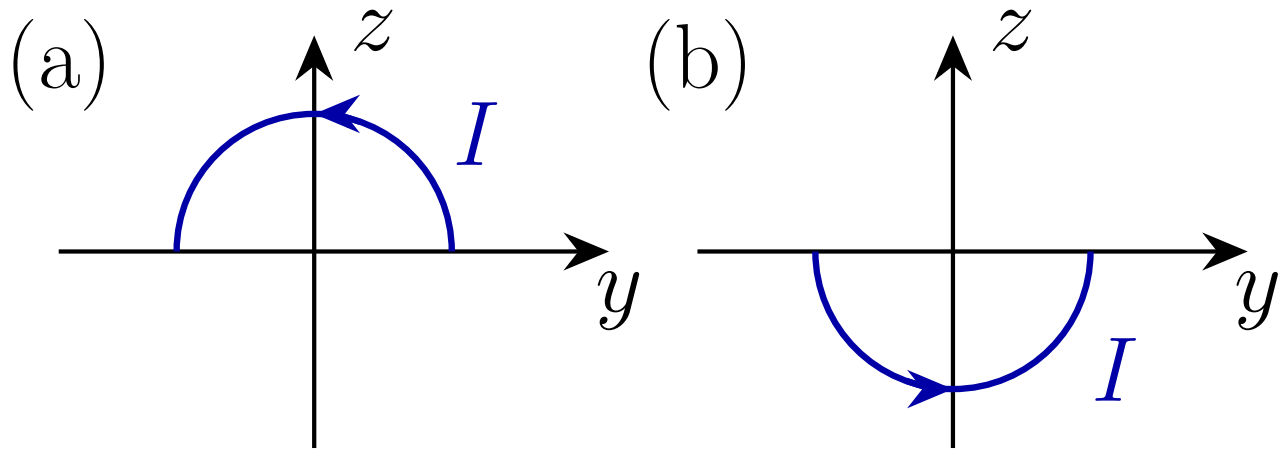

%%%%%%%%%%%%%%%%%%%%%%%%%%%%%%%%%%%%%%%%%%%%%%%%%%%%%%%%%%%%%%

%% The decomposition diagram -- Fig 4

\begin{figure*}
\centering
\begin{tikzpicture}[
    >=Stealth,
    axis/.style={black, thick, -Stealth},
    wire/.style={blue!65!black, very thick},
    currentarrow/.style={blue!65!black, very thick, -Stealth},
    every node/.style={font=\large}
]

% Parameters
\def\R{0.85}
\def\H{1.3}

% ==========================================================
% Reusable drawings
% ==========================================================

% Coordinate axes with labels
\newcommand{\axes}{
    \draw[axis] (-1.45,0) -- (1.45,0)
        node[below right] {$y$};
    \draw[axis] (0,-1.1) -- (0,1.4)
        node[above right] {$z$};
}

% Full circular loop
\newcommand{\fullcircle}{
    \axes
    \draw[wire] (0,0) circle (\R);
    % Current arrow pointing left at top
    \draw[currentarrow]
        (65:\R)
        arc[start angle=65,end angle=90,radius=\R];
}

% Two straight wires
\newcommand{\straightwires}{
    \axes
    % Left wire: downward
    \draw[currentarrow] (-\R,\H) -- (-\R,-\H);
    % Right wire: upward
    \draw[currentarrow] (\R,-\H) -- (\R,\H);
}

% Upper semicircle with vertical wires
\newcommand{\upperwithwires}{
    \axes
    % Left vertical wire: upward
    \draw[currentarrow] (-\R,0) -- (-\R,\H);
    % Right vertical wire: downward
    \draw[currentarrow] (\R,\H) -- (\R,0);
    % Upper semicircle
    \draw[wire] (\R,0)
        arc[start angle=0,end angle=180,radius=\R];
    % Current arrow pointing LEFT
    \draw[currentarrow]
        (65:\R)
        arc[start angle=65,end angle=90,radius=\R];
}

% Lower semicircle with vertical wires
\newcommand{\lowerwithwires}{
    \axes
    % Left vertical wire: upward
    \draw[currentarrow] (-\R,-\H) -- (-\R,0);
    % Right vertical wire: downward
    \draw[currentarrow] (\R,0) -- (\R,-\H);
    % Lower semicircle
    \draw[wire] (-\R,0)
        arc[start angle=180,end angle=360,radius=\R];
    % Current arrow pointing RIGHT
    \draw[currentarrow]
        (245:\R)
        arc[start angle=245,end angle=270,radius=\R];
}

% Upper semicircle only
\newcommand{\upperonly}{
    \axes
    \draw[wire] (\R,0)
        arc[start angle=0,end angle=180,radius=\R];
    \draw[currentarrow]
        (65:\R)
        arc[start angle=65,end angle=90,radius=\R];
}

% Lower semicircle only
\newcommand{\loweronly}{
    \axes
    \draw[wire] (-\R,0)
        arc[start angle=180,end angle=360,radius=\R];
    \draw[currentarrow]
        (245:\R)
        arc[start angle=245,end angle=270,radius=\R];
}

% ==========================================================
% FIRST ROW
% ==========================================================

% Full circular loop
\begin{scope}[shift={(0,0)}]
    \fullcircle
    \node at (-1.35,0.3) {$\mathbf{B}$};
\end{scope}

% Equals sign
\node at (2.1,0) {$=$};

% Straight wires
\begin{scope}[shift={(4.0,0)}]
    \straightwires
    \node at (-1.35,0.3) {$\mathbf{B}^{T}$};
\end{scope}

% Plus sign
\node at (6.0,0) {$+$};

% Upper semicircle with wires
\begin{scope}[shift={(8.0,0)}]
    \upperwithwires
    \node at (-1.35,0.3) {$\mathbf{B}^{>}$};
\end{scope}

% Plus sign
\node at (10.0,0) {$+$};

% Lower semicircle with wires
\begin{scope}[shift={(12.0,0)}]
    \lowerwithwires
    \node at (-1.35,0.3) {$\mathbf{B}^{<}$};
\end{scope}

% ==========================================================
% SECOND ROW
% ==========================================================

% Equals sign
\node at (2.1,-3.2) {$=$};

% Upper semicircle
\begin{scope}[shift={(4.0,-3.2)}]
    \upperonly
    \node[anchor=west] at (0.3,-0.8)
        {$\mathbf{B}^{>}+\frac{1}{2}\mathbf{B}^{T}$};
\end{scope}

% Plus sign
\node at (6.0,-3.2) {$+$};

% Lower semicircle
\begin{scope}[shift={(8.0,-3.2)}]
    \loweronly
    \node[anchor=west] at (0.9,-0.8)
        {$\mathbf{B}^{<}+\frac{1}{2}\mathbf{B}^{T}$};
\end{scope}

\end{tikzpicture}
\caption{Two ways to do the decomposition. Top row: Gaussian separation, with the implied current systems. Bottom row: the decomposition with physical current systems.}
\label{fig:two_decompositions}
\end{figure*}
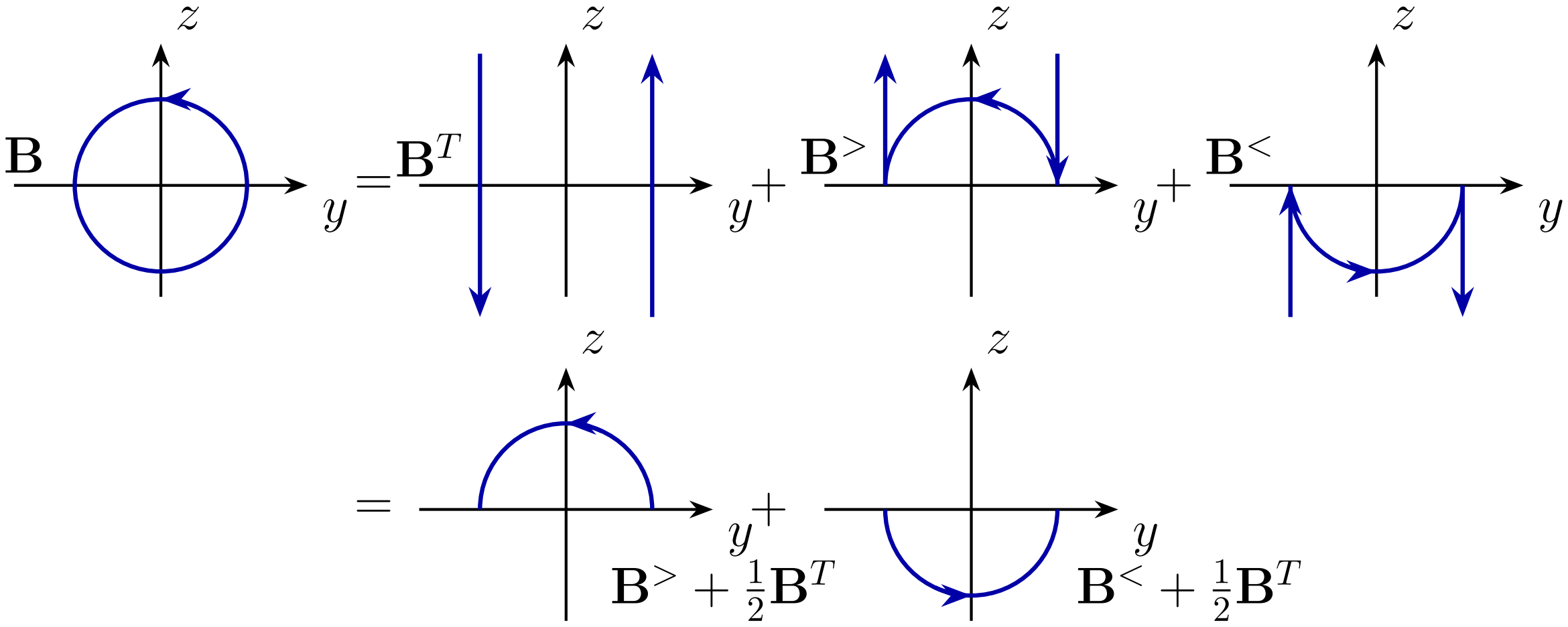

Figure~\ref{fig:two_decompositions} summarises the two decompositions of the field in the $x$-$y$ plane: Gaussian separation, and the decomposition associated with only physical currents above and below the plane, represented by Equations~(\ref{eq:B>phys}) and~(\ref{eq:B<phys}).

\section{General current distributions}
\label{sec:general_case}
The interpretation of Gaussian separation presented for the ring current distribution in Section~\ref{sec:ring_current} is straightforward to generalize. The solution to Equation~(\ref{eq:toroidal_potential_poisson}) for an arbitrary photospheric current distribution $J_z(x,y,0)$ is the Green's function solution
\begin{equation}
\begin{split}
T(x,y) = -\frac{\mu_0}{2\pi}\iint &{\rm d}x'\,{\rm d}y'\, J_z(x',y',0) \\
&\times \ln\sqrt{(x-x')^2+(y-y')^2}
\end{split}
\label{eq:toroidal_potential_general}
\end{equation}
and from Equation~(\ref{eq:def_toroidal_potential}) the toroidal field components in the $x$-$y$ plane are
\begin{equation}
B_x^T=-\frac{\mu_0}{2\pi}\int\int{\rm d}x^{\prime}{\rm d}y^{\prime}\frac{(y-y^{\prime})J_z(x^{\prime},y^{\prime})}{(x-x^{\prime})^2+(y-y^{\prime})^2}
\label{eq:B_x^T_gen}
\end{equation}
and 
\begin{equation}
B_y^T=\frac{\mu_0}{2\pi}\int\int{\rm d}x^{\prime}{\rm d}y^{\prime}\frac{(x-x^{\prime})J_z(x^{\prime},y^{\prime})}{(x-x^{\prime})^2+(y-y^{\prime})^2}.
\label{eq:B_y^T_gen}
\end{equation}

If we define $\Delta I = J_z(x^{\prime},y^{\prime})\Delta x^{\prime}\Delta y^{\prime}$, the field in the $x$-$y$ plane with components
\begin{equation}
\Delta B_x^T=-\frac{\mu_0\Delta I}{2\pi}\frac{(y-y^{\prime})}{(x-x^{\prime})^2+(y-y^{\prime})^2},
\end{equation}
\begin{equation}
\Delta B_y^T=\frac{\mu_0\Delta I}{2\pi}\frac{(x-x^{\prime})}{(x-x^{\prime})^2+(y-y^{\prime})^2}
\end{equation}
is that due a line current with strength $\Delta I$ crossing the plane at $(x^{\prime},y^{\prime})$. Hence Equations~(\ref{eq:B_x^T_gen}) and~(\ref{eq:B_y^T_gen}) are produced by the extension of the currents at the photosphere into line currents parallel to $\hat{\bm{z}}$ above and below the plane. It follows that $\bm{B}^T$, $\bm{B}^>$, and $\bm{B}^<$ involve unphysical currents analogous to the ring current case, and that the physical decomposition, involving only currents above, below, and crossing the plane, is that given by Equations~(\ref{eq:physical_decomposition}), (\ref{eq:B>phys}), and~(\ref{eq:B<phys}).

\section{Application to AR 11158} 
\label{sec:application}
It is of interest to compare $\bm{B}^\gtrless$ and $\bm{B}^\gtrless_{\rm phys}$ for solar vector magnetogram data. We use Spaceweather HMI Active Region Patches \citep[SHARP;][]{sharps} data constructed from observations by the Helioseismic and Magnetic Imager \citep[HMI;][]{hmi} onboard the \textit{Solar Dynamics Observatory} \citep[\textit{SDO};][]{sdo}. With SHARP data, a local region on the photosphere is mapped to a rectangle using a cylindrical equal area (CEA) transformation. The $x$-direction points solar west, the $y$-direction points solar north, and the $z$-direction is the upwards vertical direction from the photosphere.

\begin{figure*}
    \centering
    \includegraphics[width=0.8\linewidth]{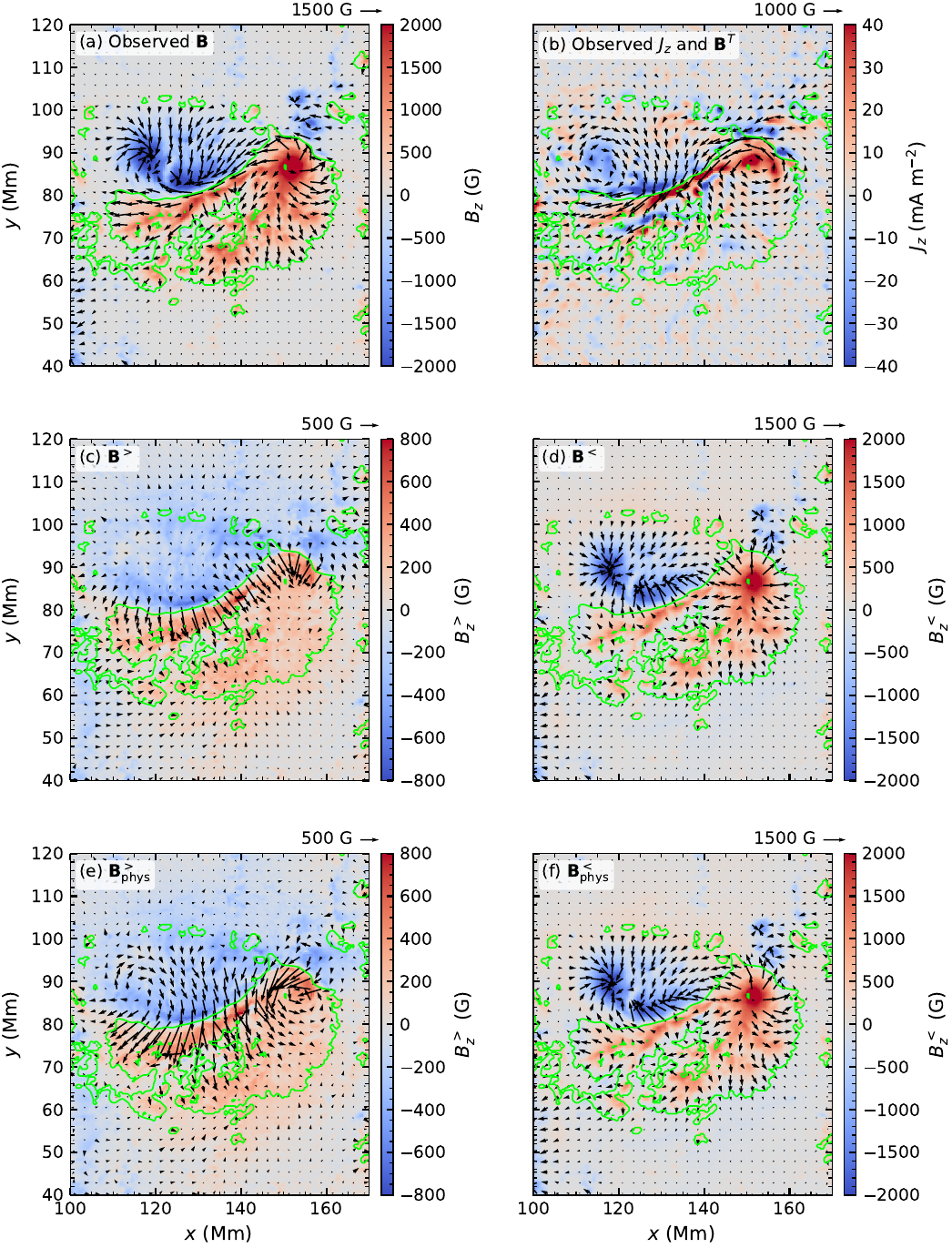}
    \caption{(a) The observed photospheric vector magnetic field, $\bm B(x,y,0)$ of AR 11158 on 2011 February 15 01:00 UT, around the central PIL. (b) The background color shows the vertical current density $J_z(x,y, 0)$ at the photosphere, and the arrows show $\bm B^T$. Panels (c) and (d) show $\bm B^>$ and $\bm B^<$ derived from the Gaussian separation method, respectively. Panels (e) and (f) show $\bm B^>_{\rm phys}$ and $\bm B^<_{\rm phys}$ as defined in Equations \eqref{eq:B>phys} and \eqref{eq:B<phys}, respectively. The green $B_z=0$ contours in all panels indicate the main PILs.}
    \label{fig:ar11158_mod_gauss_sep_fields}
\end{figure*}

Figure~\ref{fig:ar11158_mod_gauss_sep_fields} shows the results obtained using SHARP data for solar active region AR 11158 observed on 15 February 2011 at 1:00UT. This is a well-studied active region which produced an X2.2 flare at 1:44 UT \citep[see, e.g.,][]{sun2012_eruptive, wang2012ar11158, liu11158}, and the data are taken prior to the flare onset. \citet{2026ApJ..1008..177W} applied Gaussian separation to this region for data at about the same time. Here we also apply Gaussian separation, using the Fourier method presented in \citet{2026ApJ..1008..177W}.

Panel (a) in Figure~\ref{fig:ar11158_mod_gauss_sep_fields} shows the observed photospheric magnetic field, with the background color showing $B_z$ and the arrows showing $\bm B_h$. Panel (b) shows the vertical component of the electric current density, $J_z$, calculated from $B_x$ and $B_y$, in the background, and the arrows show the Gaussian separation component $\bm B^T$.  In both panels the green curves indicate polarity inversion lines (PILs), which are locations where $B_z = 0$. The active region has strong currents that cross the photosphere on either side of the central PIL, which is the location of the flare. The horizontal field $\bm{B}_h$ is strongly sheared along the PIL, i.e., runs nearly parallel to the PIL. Strongly sheared PILs are a signature of flare-producing active regions, and flares typically occur in their vicinity \citep[see, e.g., ][]{schrijver2007, green2018, toriumi2019}. 

% \begin{figure*}
%     \centering
%     \includegraphics[width=0.8\linewidth]{AR11158_Bz_Jz_overview.pdf}
%     \caption{Observations of AR 11158 on 2011 February 15 01:00 UT derived from the SHARP CEA vector magnetogram. (a) Vertical component of the photospheric magnetic field, $B_z(x,y, 0)$, over the SHARP region. Gaussian separation is applied over the entire field of view, and subsequent analysis is carried out in the region within the dashed box. (b) Vertical current density $J_z(x,y, 0)$ at the photosphere. The green $B_z=0$ contours in both panels indicate the main polarity inversion lines (PILs).}
%     \label{fig:ar11158_observations}
% \end{figure*}

Panels (c) and (d) of Figure~\ref{fig:ar11158_mod_gauss_sep_fields} show the Gaussian separation components $\bm{B}^>$ and $\bm{B}^<$ respectively. The horizontal component of $\bm{B}^>$ is nearly perpendicular to the main PIL. The structures of $\bm{B}_h^>$ and $B_z^>$ (which is negative to the north of the PIL, and positive to the south) are consistent with a large horizontal electric current above the PIL, running from west to east (right to left in the panel). Similarly, $\bm{B}_h^<$ is nearly perpendicular to the PIL, and that and the pattern of $B_z^<$ is consistent with a horizontal current parallel to and below the PIL, running from west to east. 

Panels (e) and (f) of Figure~\ref{fig:ar11158_mod_gauss_sep_fields} show $\bm{B}^>_{\rm phys}$ and $\bm{B}^<_{\rm phys}$ respectively. The field $\bm{B}^>_{\rm phys}$ shows shear along the PIL, compared to $\bm{B}^>$. The field components associated with currents on either side of the PIL (see panel (b) of the same figure) are directed along the PIL, from west to east. Panel (e) also reveals the rotation or curl of the horizontal field which is present in $\bm{B}^T$. Panel (f) is very similar to panel (d). This is because the average magnitude of $\bm{B}^<$ is much greater than the average magnitude of $\bm{B}^T$. Hence $\bm{B}^<_{\rm phys}=\bm{B}^<+\frac{1}{2}\bm{B}^T\approx \bm{B}^<$.

% \begin{figure*}
%     \centering
%     \includegraphics[width=\linewidth]{AR11158_total_B_field.pdf}
%     \caption{The observed photospheric vector magnetic field, $\bm B(x,y,0)$ of AR 11158 on 2011 February 15 01:00 UT, within the region highlighted by the dashed box in \autoref{fig:ar11158_observations}. The black arrows show the horizontal component of the field, $\bm B_h(x,y,0)$, and the background colormap shows the vertical component of the field, $B_z(x, y, 0)$. The green $B_z=0$ contours in both panels indicate the main PILs.}
%     \label{fig:ar11158_total_field}
% \end{figure*}

\section{Discussion} 
\label{sec:discussion}
In this paper we demonstrate that the components of Gaussian separation ($\bm{B}^>$, $\bm{B}^<$, and $\bm{B}^T$) if interpreted separately imply unphysical half-infinite (or infinite) vertical currents above and below the photosphere. The combination of the components produced by physical currents above (and at) the photosphere is $\bm{B}^>_{\rm phys} = \bm{B}^>+\frac{1}{2}\bm{B}^T$, and the combination produced by physical currents below (and at) the photosphere is $\bm{B}^<_{\rm phys} =\bm{B}^<+\frac{1}{2}\bm{B}^T$. The results are derived and presented in Cartesian coordinates.

The results here can be related to the Biot-Savart law decomposition of fields above the photosphere presented by \citet{schuck2024disentangling}. Specifically, the components $\bm B^>_{\rm phys}$ and $\bm B^<_{\rm phys}$ are the photospheric values of $\bm{B}_{\rm BS}(\bm{J})$ and $\bm{B}_{\rm BS}(\bm{J}^*)$ respectively, because they are the fields due to all currents in $z\geq 0$ and $z\leq 0$ respectively.  

The origin of the unphysical currents is the artificial distinction, in the \citet{backus1986} version of Gaussian separation, of the field components in the Gaussian separation surface due to currents crossing the surface, versus currents above and below the surface. Currents crossing $z=0$ must continue above and below, so it does not make sense to separate $\bm{B}^T$ from $\bm{B}^>$ and $\bm{B}^<$. Similarly, $\bm{B}^>$ and $\bm{B}^<$ are defined as potential fields due to currents in $z>0$ and $z<0$ respectively, but a vertical current crossing the photosphere will contribute to both, as well as to $\bm{B}^T$.

In the solar case, the electric currents crossing the photosphere are accepted to be the source of energy for solar flares and coronal mass ejections. Hence the interpretation presented here is important for the application of Gaussian separation to photospheric magnetic fields, and the relation of the results to models of coronal magnetic fields and currents.

%\begin{figure*}
%    \centering
%    \includegraphics[width=\linewidth]{Bh_mag_comparison_AR11158.pdf}
%    \caption{Comparison of the magnitudes of the horizontal component of the Gaussian separation fields and the modified versions. Panels (a) and (b) show $|\bm B_h^>|$ from the Gaussian separation method, and $|\bm B^>_{h,\rm mod}|$. Panels (d) and (e) show $|\bm B_h^<|$ from the Gaussian separation method, and $|\bm B^<_{h,\rm mod}|$. Panels (c) and (f) both show $\frac{1}{2} |\bm B^T|$, which is the term added to the Gaussian separation fields, for comparison. Note the difference in the colormap saturation. }
%    \label{fig:ar11158_mag_bh_mod_comparison}
%\end{figure*}

%\begin{figure*}
%    \centering
%    \includegraphics[width=\linewidth]{AR11158_b_bs_j_b^>_mod_comparison.pdf}
%    \caption{\textcolor{red}{(We should decide whether we want to discuss this comparison)} A comparison of two methods of decomposing the photospheric magnetic field applied to the CFIT solution for AR 11158 on 2011 February 15 01:00 UT. Panels (a) and (c) show $\bm B_{\rm BS} (\bm J)$ and $\bm B_{\rm BS} (\bm J^*)$ respectively at the lower boundary of the CFIT solution, as defined in \citet{schuck2024disentangling}. Panels (b) and (d) show $\bm B^>_{\rm mod}$ and $\bm B^<_{\rm mod}$, as defined in Equations \eqref{eq:B^>_mod_def} and \eqref{eq:B^<_mod_def} respectively at the lower boundary of the CFIT solution.}  
%    \label{fig:placeholder}
%\end{figure*}
%% Please use the acknowledgment and contribution environments. This will 
%% be anonomyized when the "anonymous" style option is used. 
\begin{acknowledgments}
MSW and AGI acknowledge support from the Australian Research Council via the Discovery Project grant DP230101240. We thank Stuart A. Gilchrist for the Python code for Gaussian separation, which as been made available online \citep[][]{gilchrist_gauss_sep_code}. Any opinions, findings, conclusions, or recommendations expressed in this material are those of the authors and do not necessarily reflect the views of the Australian Research Council. 
\end{acknowledgments}

\begin{contribution}
%%This section gives authors the space to recognize author contributions. The text inside this environment is NOT counted towards the total word quanta. At a minimum, manuscripts are expected to include this text:

MSW provided the theoretical basis for the manuscript and wrote most of it. AGI did the analysis of solar data, contributed to the interpretation of the data, and wrote parts of the manuscript. No GenAI was used in this research or in writing the manuscript, apart from assistance with code for the figures.

%% But authors are expected to provide more specific details, e.g. 
%%
%%SC was responsible for writing and submitting the manuscript.
%%WWM came up with the initial research concept and edited the manuscript.
%%OTS obtained the funding and edited the manuscript.
%%EBF provided the formal analysis and validation. He also edited the manuscript.
%%GEH Supervised the undergraduates, wrote the software and administers the project github and Zenodo repositories.
%%
%% Authors can use the Contributor Role Taxonomy (CRediT) at
%% for ideas on how write a good statement tailored to their needs.

\end{contribution}




%% For this sample we use BibTeX plus aasjournalv7.bst to generate the

\bibliography{bibliography}{}
\bibliographystyle{aasjournalv7}



\end{document}